%% file: paper.tex
\documentclass[aps,prl,reprint,amsmath,amssymb,floatfix,nobibnotes]{revtex4-2}
\pdfoutput=1
\usepackage{amsmath,amssymb,xcolor,epsfig}
\usepackage{graphicx,textcomp}
\usepackage[stretch=50]{microtype}
\usepackage{braket}
\usepackage{physics}
\usepackage{slashed}
\usepackage{simplewick}
\usepackage{cancel}
\usepackage{extarrows}
\usepackage{booktabs,tabularx}
\usepackage[offset=1.25em]{simpler-wick}
\usepackage{tcolorbox}
\usepackage[hidelinks]{hyperref}
\usepackage{etoolbox}

\makeatletter
\patchcmd{\@bibdataout@aps}{author="08"}{author="48"}{}{}
\patchcmd{\@bibdataout@aps}{author="08"}{author="48"}{}{}
\makeatother

\newcommand{\be}{\begin{equation}}
\newcommand{\ee}{\end{equation}}

\usepackage{tikz-cd}
\usetikzlibrary{arrows.meta}

\usepackage{youngtab}
\Yboxdim{4pt}
\newcommand{\bpm}{\begin{pmatrix}}
\newcommand{\epm}{\end{pmatrix}}

\def\0{{\sst{(0)}}}
\def\1{{\sst{(1)}}}
\def\2{{\sst{(2)}}}
\def\3{{\sst{(3)}}}
\def\4{{\sst{(4)}}}
\def\5{{\sst{(5)}}}
\def\6{{\sst{(6)}}}
\def\7{{\sst{(7)}}}
\def\8{{\sst{(8)}}}
\def\sst#1{{\scriptscriptstyle #1}}

\def\ie{\begin{equation}\begin{aligned}}
\def\fe{\end{aligned}\end{equation}}

\begin{document}

\title{Level spacing crossovers and quantum chaos in the D1-D5 CFT}

\author{Nathan Benjamin}
\email{nathanbe@usc.edu}
\author{Haoyu Zhang}
\email{haoyuz64@usc.edu}
\affiliation{Department of Physics and Astronomy,
University of Southern California, Los Angeles, CA 90089, USA}

\begin{abstract}
We numerically study the level-spacing statistics of near-BPS states in deformations of the symmetric orbifold theory $\text{Sym}^N(T^4)$ by using the second-order deformed Hamiltonian. We fix the conformal weight $h$ and the $R$ charges, and vary $N$. We find numerical evidence for GOE-like level repulsion at small $N$, when $h/N=O(1)$. As $N$ increases, level repulsion weakens, and the spacing distribution becomes approximately Poisson-like over an intermediate range of $N$. As $N$ further increases, the spectrum develops even more small spacings, which is consistent with near-degenerate lifting energies in the approximately factorized planar limit. Our results suggest a smooth evolution of spectral statistics as $N$ changes.
 
\end{abstract}

\maketitle
\section{Introduction}
Generic nonintegrable quantum systems are expected to exhibit signatures of quantum chaos~\cite{Bohigas:1984,Guhr:1998,Haake:2010}. These can be studied through both spectral statistics and dynamical observables. The diagnostic we focus on in this paper is level-spacing statistics. Chaotic systems typically exhibit level repulsion similar to that of random-matrix theory, whereas integrable systems typically exhibit Poissonian statistics~\cite{Berry:1977}.

Theories holographically dual to semiclassical Einstein gravity provide a particularly interesting setting for studying quantum chaos \cite{Shenker:2013pqa}. Black holes in such theories are maximally chaotic in the sense that their out-of-time-ordered correlators saturate the bound on the Lyapunov exponent \cite{Maldacena:2015waa}. Relatedly, their spectral form factor and level spacing statistics exhibit random matrix theory-like behavior \cite{Cotler:2016fpe,You:2016ldz}. However, Kaluza-Klein modes and perturbative strings (which are below the black hole threshold) need not obey the same chaotic signatures. This motivates us to study how spectral statistics change as one moves between these two regimes.

Computing level-spacing distributions in strongly coupled holographic theories for generic quantum states is a difficult problem. Several studies have investigated these statistics perturbatively~\cite{McLoughlin:2020zew, McLoughlin:2022jyt, Chen:2024oqv, Gaberdiel:2026jor, Zhang:2026jnf, Haehl:2026fhx,Gaberdiel:2026uaw}.  Signatures of random-matrix statistics have been observed at finite $N$, whereas states with $O(1)$ energies have been found to exhibit Poisson-like level-spacing distributions in the planar limit. These findings raise a natural question: at fixed quantum numbers, does the level-spacing distribution cross over from random-matrix to Poisson statistics as $N$ increases? 

In this paper, we investigate this question in the D1D5 CFT for near-BPS states, using conformal perturbation theory to second order around the symmetric-orbifold point.  There have been extensive studies on the deformation and its effect on the spectrum \cite{Gava:2002xb,Avery:2010er,Avery:2010hs,Gaberdiel:2015uca,Guo:2019ady,Keller:2019suk,Guo:2020gxm,Benjamin:2021zkn,Gaberdiel:2023lco,Frolov:2023pjw,Gaberdiel:2024nge,Gaberdiel:2025smz,Bintanja:2026uwk}. We analyze the level-spacing distribution of the second-order lifting operator \footnote{See also other probes of chaos in the D1D5 system \cite{Balasubramanian:2016ids,Belin:2017jli,Lin:2022rzw,Lin:2022zxd,Chen:2024oqv,Belin:2025nqd,Chen:2026vml}}.
We study the spacing at fixed energy and charges, and vary $N$. At small $N$, we find spacing distributions close to the Wigner surmise for the Gaussian orthogonal ensemble (GOE). As $N$ increases, the distributions become closer to Poisson over an intermediate range, while at larger $N$ an excess of very small spacings develops. The final distributions are plotted in Fig. \ref{fig:h3-spacing-followN}.

\begin{figure*}[tp]
    \centering
    \resizebox{0.9\linewidth}{!}{\input{figures/q_cycle_shapes.tikz}}
    \caption{Cycle shapes connected by one action of $Q$ through $\tilde j=2$.
    Blue solid arrows join two cycles and red dashed arrows split one.
    Every arrow raises $\tilde j$ by $1/2$. }
    \label{fig:q-cycle-shapes}
\end{figure*}
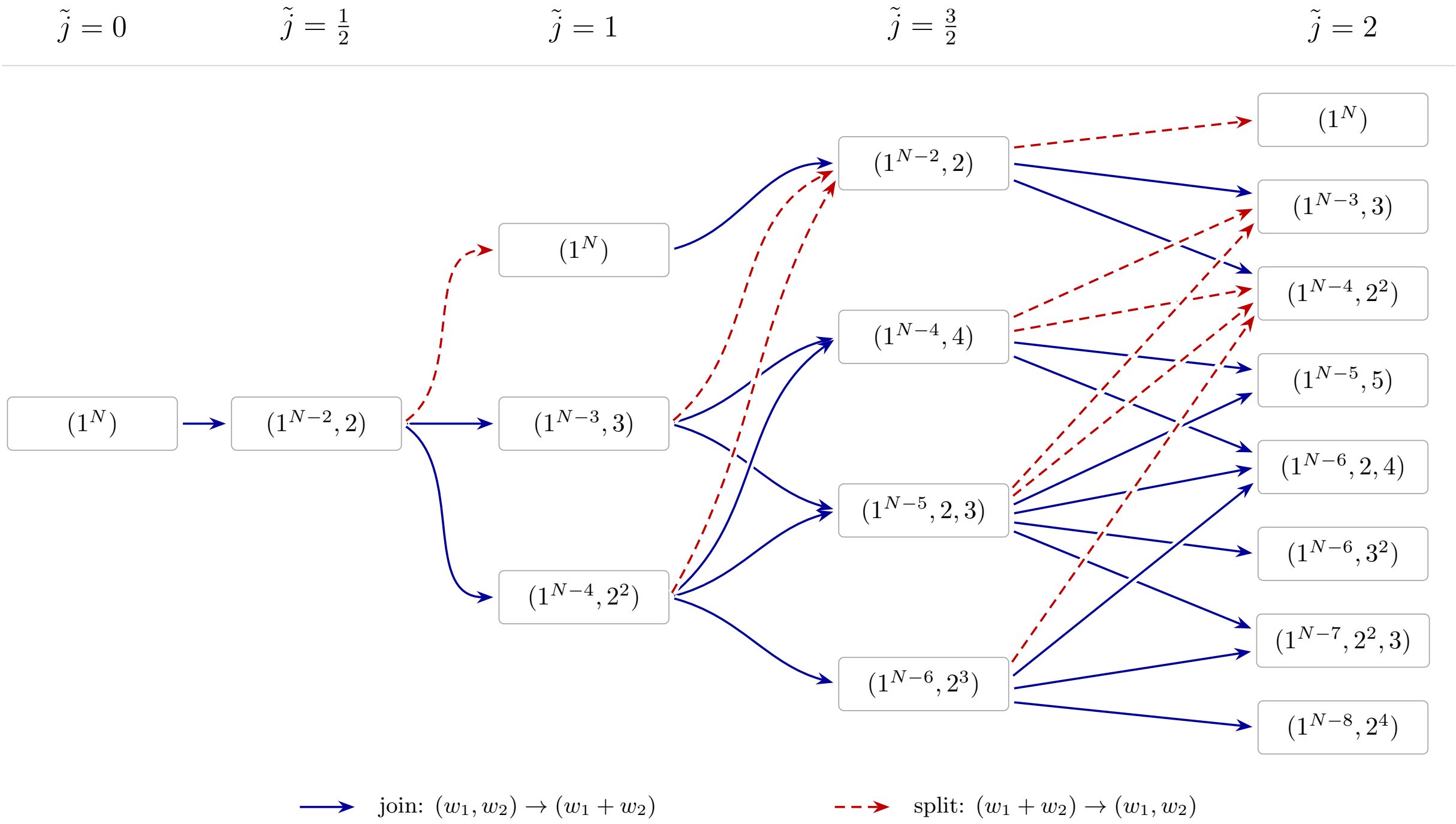

\section{Setup}
\paragraph*{Deformed Hamiltonian.}
We study the second-order lifting operator acting on a degenerate subspace of orbifold BPS states at finite $N$. We focus on $\frac{1}{4}$-BPS states that saturate the right-moving BPS bound at the orbifold point and carry nontrivial left-moving excitations. Orbifold $\frac{1}{4}$-BPS states are labeled by the quantum numbers $(h,j,\tilde{h}=\tilde{j})$, where $h, \tilde h$ are the left-moving and right-moving conformal weights, and $j, \tilde j$ are the left and right $SU(2)_R$ spins. Their degeneracy can be counted by the DMVV formula \cite{Dijkgraaf:1996xw}.
Under the exactly marginal deformation, short multiplets can recombine into long multiplets and acquire anomalous dimensions \cite{Eguchi:1987sm,Eguchi:1987wf}. Their second-order anomalous dimensions are determined by a deformed Hamiltonian, which can be expressed in terms of the first-order deformed right-moving supercharge $Q$~\cite{Gava:2002xb,Guo:2019pzk,Gaberdiel:2023lco,Chang:2025rqy}:
\begin{equation}
    H=\{Q,Q^\dagger\}.
\end{equation}
Throughout, we refer to $H$ as the deformed Hamiltonian. 

Our aim is to study the level-spacing distributions of $H$ within sectors of fixed conserved quantum numbers. The eigenvalues of $H$ are degenerate with respect to global symmetries; we resolve these global symmetries before analyzing the level spacing. As discussed in \cite{Chang:2025wgo}, the deformed Hamiltonian $H$ can be decomposed into blocks labeled by irreducible representations of the right-moving $SU(2)$ outer-automorphism current representation. We focus on the singlet sector in this paper, since it contains states in the maximally twisted sector and typically yields larger Hamiltonian blocks. The deformation also preserves the left-moving global symmetry $SU(2)_a\times SU(2)_b$~\cite{Gaberdiel:2025smz}. We therefore further decompose each fixed-charge BPS subspace into irreducible representations of this symmetry and diagonalize $H$ on the associated multiplicity spaces. Furthermore, at fixed quantum numbers, the spectrum contains both left-moving and right-moving primary and descendant states. Descendants inherit the anomalous dimensions of their corresponding primaries, and we also remove the resulting degeneracies. 

Additional repetitions arise from superconformal multiplet recombination. At the shortening threshold, the relevant long-multiplet character decomposes as
\begin{equation}
\chi^{\mathrm{long}}_{\tilde h=\tilde j,\tilde j}
=
\chi^{\mathrm{short}}_{\tilde{j}}
+2\chi^{\mathrm{short}}_{\tilde{j}+\frac{1}{2}}
+\chi^{\mathrm{short}}_{\tilde{j}+1},
\label{eq:recomb}
\end{equation}
where $\chi^{\mathrm{short}}_{\tilde{j}}$ denotes the character of a short multiplet with right-moving spin $\tilde{j}$; our conventions of the character expansion match those in Sec. 3 of \cite{Benjamin:2016pil}, except our definition of $\tilde j$ differs by a factor of $2$. Each multiplet that lifts at second order therefore contributes the same positive lifting eigenvalue to the sectors $(h,j,\tilde{j})$, $(h,j,\tilde{j}+\frac{1}{2})$, and $(h,j,\tilde{j}+1)$, with the multiplicities indicated above. We remove the repetitions associated with recombining multiplets as in Eq. (\ref{eq:recomb}).  We denote states in this resolved sector as independent primaries. We then compute level-spacing distributions of states with positive (i.e. nonzero, since negative lifting is forbidden by unitarity) eigenvalues of the Hamiltonian within this sector.

\section{Increasing \texorpdfstring{\(N\)}{N}}
As we increase $N$, we distinguish changes in the number of available states from changes in the Hamiltonian matrix elements. 

States in the symmetric product orbifolds are organized by the conjugacy classes of the symmetric group, which are in one-to-one correspondence with the integer partitions. Each integer partition is associated with a cycle shape. At fixed $(h,j,\tilde{j})$, the number of possible nontrivial cycle shapes and excitation patterns is bounded independently of $N$. Indeed, a right-moving BPS state on a cycle of length $w$ satisfies $\tilde{j}_{w}\geq (w-1)/2$ \cite{Lunin:2001pw}, so the nontrivial cycle lengths obey
\be
\sum_{i:w_i>1}(w_i-1)\leq 2\tilde{j}.
\label{eq:boundw}
\ee
This bounds both the number and the lengths of the nontrivial cycles. For each cycle shape, the fixed conformal weights $h$ and $\tilde{h}=\tilde{j}$ allow only finitely many excitations. This also bounds the number of excited length-one cycles, since the seed theory has a gap above the NS vacuum.

At small $N$, some cycle shape configurations compatible with these quantum numbers (e.g. compatible with (\ref{eq:boundw})) require more copies of the seed theory than $N$. As $N$ increases, additional cycle shapes become available until some threshold when no more new cycle shapes can contribute. Beyond this threshold, additional excited length-one cycles may still become available, but their number is bounded by the fixed quantum numbers. Once both the cycle shapes and excitation patterns have stabilized, further increases in $N$ will only add length-one NS-vacuum spectators. The orbifold degeneracy at fixed $(h,j,\tilde{j})$ therefore stabilizes \footnote{This stabilization can also be checked from the fixed-charge coefficients of the refined orbifold BPS partition function, obtained from a DMVV-type product formula~\cite{Dijkgraaf:1996xw}.}.

The Hamiltonian matrix elements nevertheless retain an $N$-dependence through the normalization of $S_N$-invariant states and the combinatorics of the deformation. Above the stabilization threshold, the size of the Hamiltonian is independent of $N$. This allows us to study how changes in the relative matrix elements affect the spectral statistics while keeping the number of states fixed.

\begin{figure*}[tp]
 \centering
 \includegraphics[width=0.8\textwidth]{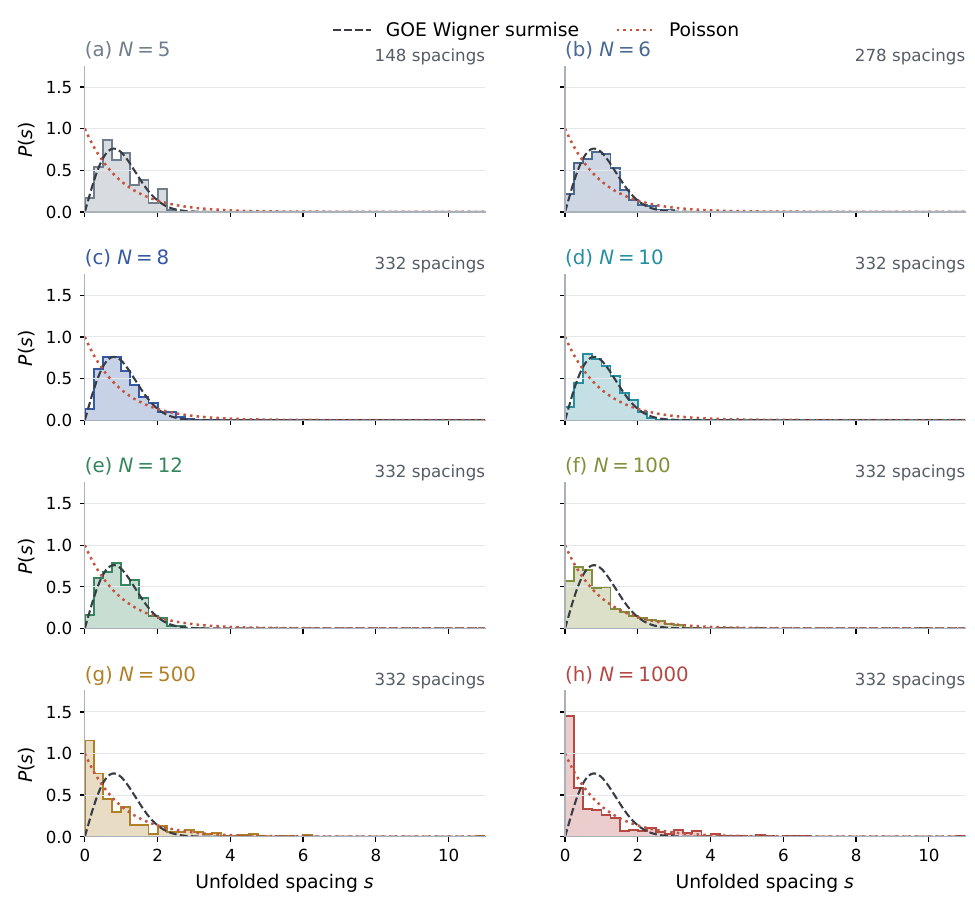}
 \caption{Nearest-neighbor spacings of positive primary lifting energies in
 the fourth column of Fig. \ref{fig:q-cycle-shapes} at $(h,j,\tilde j)=(3,0,3/2)$ and
 $(C_a,C_b)=(0,3/4)$. Each spectrum
 is unfolded independently using an integrated Gaussian density estimate.
 We discard the nearest integer to $5\%$ of the spacings at each end in
 energy order, then normalize the retained spacings to unit mean. The data we used to generate the plot are presented in the ancillary file \texttt{data.tex}.
 }
 \label{fig:h3-spacing-followN}

 \medskip
 \includegraphics[width=0.85\textwidth]{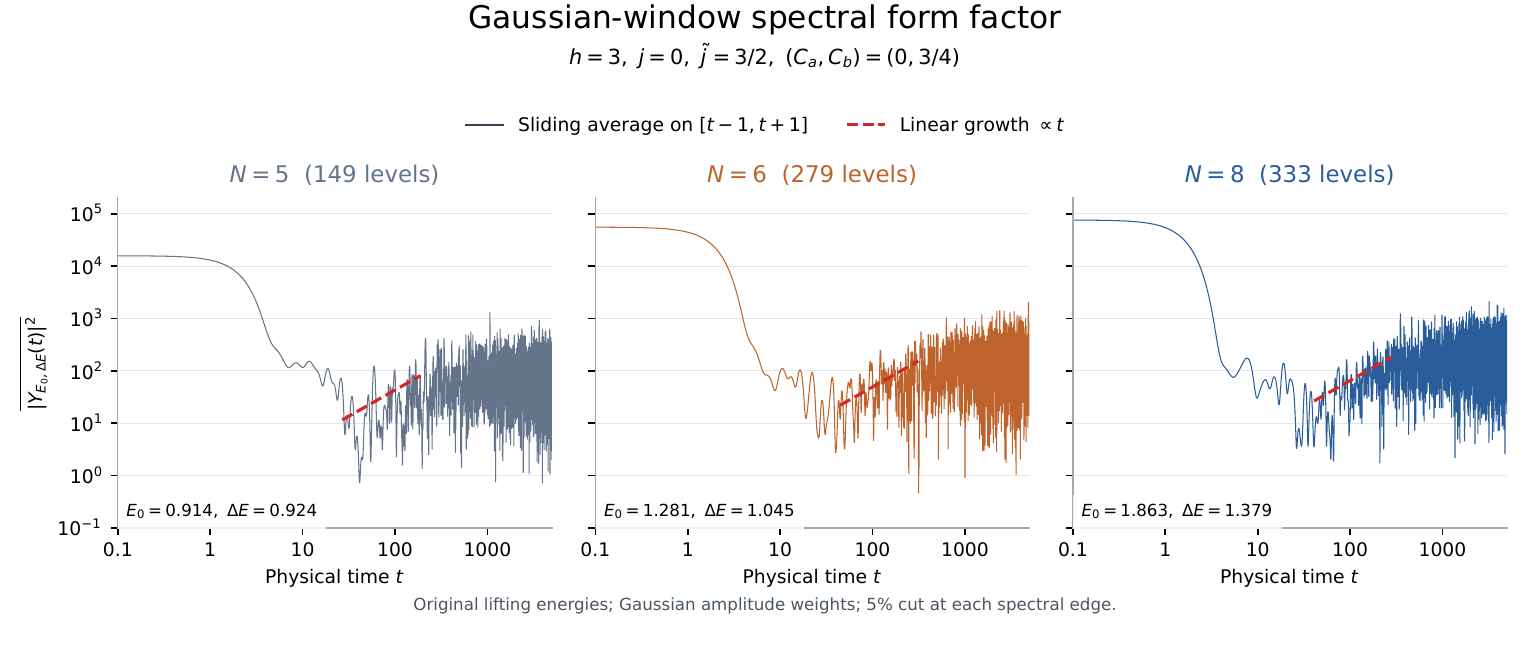}
 \caption{Gaussian-window spectral form factor for the $N=5,6,8$ spectra
 in Fig.~\ref{fig:h3-spacing-followN}. The curves show the sliding average
 over $[t-1,t+1]$. The red dashed lines indicate linear growth in $t$.}
 \label{fig:spectral_form_factor}
\end{figure*}
\paragraph*{\texorpdfstring{$Q$}{Q} action.}
The first-order deformed supercharge $Q$ acts on cycle shapes by joining
two cycles into a longer cycle or splitting one cycle into two. We choose
the component with $\Delta\tilde j=\tfrac12$; both joining and splitting
therefore connect adjacent right-moving R-charge sectors.
Figure~\ref{fig:q-cycle-shapes} follows these channels through $\tilde j=2$.

As illustrated in the figure, at finite $N$, the first-order supercharge $Q$ can map states with different cycle structures into the same intermediate cycle sector. States can mix when there is nonzero overlap between their $Q$-images (which generates off-diagonal contributions to the second-order lifting operator). We expect this mixing to produce level repulsion at small $N$. As $N$ increases, however, mixing between sectors can get increasingly suppressed. Therefore, we expect there to be a competition between the growth of orbifold state degeneracy and the interaction strength getting weaker.

This suppression can be understood from the leading large $N$ action of $Q$, which joins a nonvacuum cycle to a length-one vacuum spectator, or splits off such a spectator~\cite{Gaberdiel:2026jor,Zhang:2026jnf}. Processes that join two nonvacuum cycles or split one cycle into two nonvacuum cycles are parametrically suppressed. This suggests an emergent conservation of the number of nonvacuum single-cycle constituents in the planar limit, consistent with large-$N$ factorization. In other words, in the planar regime, particle numbers are conserved. We present the decomposition of planar energy and the level spacing distributions of single particles in the ancillary file \texttt{data.tex}. The level spacing distribution in the planar limit was found to satisfy the Poisson distribution in \cite{Gaberdiel:2026jor,Zhang:2026jnf,Gaberdiel:2026uaw}.

\section{Spectral statistics at fixed conformal weight}
\label{sec:fixed-h-spacing}

Figure~\ref{fig:h3-spacing-followN} shows the nearest-neighbor spacings of the
fourth column of Figure \ref{fig:q-cycle-shapes} at
\[
\begin{gathered}
 h=3,\qquad j=0,\qquad\tilde j=\tfrac32,\\
 (C_a,C_b)=(0,\tfrac34),
\end{gathered}
\]
where $(C_a,C_b)$ denotes the Casimirs of the global symmetry $SU(2)_a\times SU(2)_b$. Table~\ref{tab:h3-primary-counts} gives the primary counts in this sector.
The first independent positive lifts occur at $N=5$.
\begin{table}[t]
    \centering
    \small
    \setlength{\tabcolsep}{3pt}
    \renewcommand{\arraystretch}{1.2}
    \begin{tabular}{@{}c r r r r@{}}
        \toprule
        $N$ & Left orbifold & Independent & Zero lift & Positive lift \\
            & primaries & primaries & & \\
        \midrule
        $4$ & $116$ & $23$  & $23$ & $0$   \\
        $5$ & $341$ & $178$ & $13$ & $165$ \\
        $6$ & $509$ & $322$ & $13$ & $309$ \\
        $7$ & $564$ & $373$ & $13$ & $360$ \\
        $\geq 8$ & $573$ & $382$ & $13$ & $369$ \\
        \bottomrule
    \end{tabular}
    \caption{Primary counts in the fourth column of Fig. \ref{fig:q-cycle-shapes} at $(h,j,\tilde j)=(3,0,3/2)$ and $(C_a,C_b)=(0,3/4)$, in the outer-$SU(2)$ singlet. The last two columns split the independent primaries by their second-order lift.}
    \label{tab:h3-primary-counts}
\end{table}

\section{Adjacent gap ratio}\label{appen:Adjacent_gap_ratio} 

For each $N$, let $E_1\leq\cdots\leq E_L$ be the positive lifting
energies of the independent primaries in the sector of
Table~\ref{tab:h3-primary-counts}, including multiplicities. We use the
raw gaps $d_i=E_{i+1}-E_i$ and form the bounded ratio \cite{Atas:2013ratios}
\begin{equation}
 r_i=\frac{\min(d_i,d_{i+1})}{\max(d_i,d_{i+1})}.
\end{equation}
$r_i$ is defined so that rescaling energies does not affect the gap ratio. We compute it directly from the original energies without any unfolding, and apply the same $5\%$ spectral cut as in 
Fig.~\ref{fig:h3-spacing-followN}, and average over pairs of consecutive gaps. A pair with exactly one zero gap contributes zero, and a pair with two zero gaps is omitted.

Figure~\ref{fig:adjacent-gap-ratio} shows that the mean ranges from
$0.5077$ to $0.5486$ over $5\leq N\leq12$. At larger $N$ it decreases
through $0.4979$ at $N=100$ and $0.3958$ at $N=500$, reaching $0.3709$
at $N=1000$, just below the Poisson value. The number of ratios is fixed
at 331 throughout $N\geq8$ in the figure.

\begin{figure}[htbp]
\centering
\begin{tikzpicture}[x=1cm,y=1cm,font=\footnotesize]
  \node at (0.35,0.32) {$N$};
  \node at (5.90,0.32) {$\langle r\rangle$};
  \node at (7.15,0.32) {Pairs};
  \draw[densely dashed] ({1+19.5*(0.386294-0.35)},0.08)
    -- ++(0,-3.43);
  \node[above] at ({1+19.5*(0.386294-0.35)},0.08) {Poisson};
  \draw[densely dotted] ({1+19.5*(0.5307-0.35)},0.08)
    -- ++(0,-3.43);
  \node[above] at ({1+19.5*(0.5307-0.35)},0.08) {GOE};
  \foreach \sizeN/\avgR/\nPairs [count=\rowno] in
    {5/0.5438/147,6/0.5391/277,7/0.5193/322,8/0.5077/331,
     10/0.5486/331,12/0.5422/331,50/0.5163/331,100/0.4979/331,
     500/0.3958/331,1000/0.3709/331}{
    \node at (0.35,{-0.32*\rowno}) {$\sizeN$};
    \fill[blue!55!black] ({1+19.5*(\avgR-0.35)},{-0.32*\rowno})
      circle (1.7pt);
    \node at (5.90,{-0.32*\rowno}) {$\avgR$};
    \node at (7.15,{-0.32*\rowno}) {$\nPairs$};
  }
  \draw[thin] (1,-3.4) -- (5.10,-3.4);
  \foreach \tickval in {0.35,0.40,0.45,0.50,0.55}{
    \draw ({1+19.5*(\tickval-0.35)},-3.4) -- ++(0,-.07)
      node[below,font=\scriptsize] {$\tickval$};
  }
\end{tikzpicture}
\caption{Mean adjacent-gap ratio of the positive lifts in the fourth column of Fig. \ref{fig:q-cycle-shapes}.
The last column counts the adjacent gap pairs entering each mean.
The vertical lines mark the Poisson value $2\ln 2-1\simeq0.3863$ and
the large-matrix GOE value $0.5307$~\cite{Atas:2013ratios}.}
\label{fig:adjacent-gap-ratio}
\end{figure}

\section{Spectral form factor}
Random matrix universality implies a linear growth in the spectral form factor at intermediate
times. Following \cite{Chen:2024oqv}, we compute the spectral form factor
\be
|Y_{E_0,\Delta E}(t)|^2
=
\left|
\sum_i
\exp\!\left[-\frac{( \delta E_i-E_0)^2}{2(\Delta E)^2}\right]
e^{-i \delta E_i t}
\right|^2.
\ee
where $\delta E_i =\frac{N(N-1)}{\pi^2}E_i$. Figure~\ref{fig:spectral_form_factor} shows the result for the same lifting
energies used in the level-spacing analysis.

\section{Discussion}
In this paper, we studied the level-spacing distribution of the second-order lifting operator at finite $N$, focusing on the sector $h=3$, $j=0$, and $\tilde j=3/2$. In the symmetry sector of Table~\ref{tab:h3-primary-counts}, the number of independent positive lifts grows from $165$ at $N=5$ to $369$ at $N\geq 8$. All larger values of $N$ examined have the same number of positive lifts, allowing us to compare their spacing distributions at fixed level count as the Hamiltonian matrix elements change.

At small $N$, we find level-spacing distributions close to the GOE Wigner surmise. This is qualitatively consistent with the expectation that random-matrix statistics emerge when $h/N=O(1)$. The characteristic BTZ scale is $h=c/24 + O(c^0)=N/4 + O(N^0)$ \cite{Strominger:1997eq}  \footnote{We use $h \sim N/4$ as a heuristic scale, since a black hole interpretation at a fixed charge sector also depends on the right-moving quantum numbers.}. For $h=3$, the excitation energy lies above this scale when $N \lesssim 12$. (Of course, this BTZ scale is only trustworthy at large $N$, but nevertheless we extrapolate it to finite $N$ in this paper.) As $N$ increases, two competing effects influence the spectral statistics: the growth of the dimension of the Hilbert space and the suppression of interactions between different cycle structures. At $N=8$, the retained primary count already equals that at $N=1000$, yet the two panels have markedly different spacing distributions. 

In contrast, when $h=O(1)$ and $N\to\infty$, the excitation energy lies far below the black-hole scale, and we do not expect to get strongly chaotic spectral statistics. We find that level repulsion weakens as $N$ increases, with the spacing becoming approximately Poisson-like for intermediate values of $N$. At even larger $N$, the spectrum develops even more small spacings compared to Poissonian statistics. At large $N$, this is due to an emergent Fock space description where interactions between states of different particle number are suppressed. After resolving the additional quantum numbers associated with the number of nonvacuum single-cycle excitations (i.e. particle number), we expect the spectral statistics to approach Poisson behavior.
 
While our analysis is restricted to the second-order lifting operator near the symmetric orbifold point, it provides evidence for a crossover between different regimes of spectral statistics as $h/N$ varies. To further support this crossover, a natural next step is to study how the level-spacing distribution changes as $h$ increases at fixed $N$. It would also be interesting to investigate whether similar behavior occurs in other holographic systems.

\section*{Acknowledgements} 
We would like to thank Chi-Ming Chang, Yiming Chen, Matthias Gaberdiel, Bin Guo, Ho Tat Lam, Ji Hoon Lee, Wei Li, Conghuan Luo, Nick Warner, and Zhenbin Yang for helpful discussions. This work is supported by the U.S. Department of Energy, Office of Science, Office of High Energy Physics under Award
No. DE-SC0026324.

\section*{AI statement}
We first computed the energy levels at several quantum numbers and small values of $N$ by hand, and then used ChatGPT Astra 6 and Astra 6.2 to help write code to generalize the computation to any $N$ and higher $h$. We also used the same models to process the resulting data, including creating the figures.

\bibliography{prl-refs}

\onecolumngrid
\vspace*{2\baselineskip}
\appendix

\end{document}

%% file: figures/q_cycle_shapes.tikz
\begin{tikzpicture}[
    x=1cm,y=1cm,
    cycle/.style={draw=black!35,fill=white,rounded corners=2pt,
        minimum width=2.35cm,minimum height=0.72cm,
        inner xsep=7pt,inner ysep=5pt,font=\normalsize},
    charge/.style={font=\large,inner sep=0pt},
    qflow/.style={-{Stealth[length=2.3mm,width=1.7mm]},
        line width=0.85pt,shorten <=2pt,shorten >=2pt,
        preaction={draw=white,line width=3.2pt,solid}},
    qjoin/.style={qflow,draw=blue!60!black},
    qsplit/.style={qflow,draw=red!75!black,dash pattern=on 4pt off 2.5pt}
]
    \node[charge] at (0,5.50) {$\tilde j=0$};
    \node[charge] at (3.1,5.50) {$\tilde j=\tfrac12$};
    \node[charge] at (6.8,5.50) {$\tilde j=1$};
    \node[charge] at (11.5,5.50) {$\tilde j=\tfrac32$};
    \node[charge] at (17.3,5.50) {$\tilde j=2$};
    \draw[black!18] (-1.25,4.95) -- (18.85,4.95);

    \node[cycle] (a) at (0,0) {$(1^N)$};
    \node[cycle] (b) at (3.1,0) {$(1^{N-2},2)$};

    \node[cycle] (c1) at (6.8,2.4) {$(1^N)$};
    \node[cycle] (c3) at (6.8,0) {$(1^{N-3},3)$};
    \node[cycle] (c22) at (6.8,-2.4) {$(1^{N-4},2^2)$};

    \node[cycle] (d2) at (11.5,3.6) {$(1^{N-2},2)$};
    \node[cycle] (d4) at (11.5,1.2) {$(1^{N-4},4)$};
    \node[cycle] (d23) at (11.5,-1.2) {$(1^{N-5},2,3)$};
    \node[cycle] (d222) at (11.5,-3.6) {$(1^{N-6},2^3)$};

    \node[cycle] (e1)    at (17.3, 4.20) {$(1^N)$};
    \node[cycle] (e3)    at (17.3, 3.00) {$(1^{N-3},3)$};
    \node[cycle] (e22)   at (17.3, 1.80) {$(1^{N-4},2^2)$};
    \node[cycle] (e5)    at (17.3, 0.60) {$(1^{N-5},5)$};
    \node[cycle] (e24)   at (17.3,-0.60) {$(1^{N-6},2,4)$};
    \node[cycle] (e33)   at (17.3,-1.80) {$(1^{N-6},3^2)$};
    \node[cycle] (e223)  at (17.3,-3.00) {$(1^{N-7},2^2,3)$};
    \node[cycle] (e2222) at (17.3,-4.20) {$(1^{N-8},2^4)$};

    \draw[qjoin] (a.east) -- (b.west);                    
    \draw[qjoin] (b.east) -- (c3.west);                   
    \draw[qjoin] (b.east) to[out=-35,in=180] (c22.west);  

    \draw[qjoin] (c1.east) to[out=15,in=180] (d2.west);   
    \draw[qjoin] (c3.east) to[out=15,in=195] (d4.west);   
    \draw[qjoin] (c3.east) to[out=-15,in=165] (d23.west);  
    \draw[qjoin] (c22.east) to[out=40,in=215] (d4.west);  
    \draw[qjoin] (c22.east) to[out=15,in=195] (d23.west);  
    \draw[qjoin] (c22.east) to[out=-15,in=165] (d222.west);

    \draw[qsplit] (b.east) to[out=35,in=180] (c1.west);    
    \draw[qsplit] (c3.east) to[out=40,in=205]
        ([yshift=-2pt]d2.west);                         
    \draw[qsplit] (c22.east) to[out=60,in=240]
        ([yshift=-5pt]d2.west);                         

    \draw[qjoin]  ([yshift=0pt]d2.east)    -- ([yshift=5pt]e3.west);      
    \draw[qjoin]  ([yshift=-6pt]d2.east)   -- ([yshift=7pt]e22.west);     
    \draw[qjoin]  ([yshift=-2pt]d4.east)   -- ([yshift=4pt]e5.west);      
    \draw[qjoin]  ([yshift=-7pt]d4.east)   -- ([yshift=5pt]e24.west);     
    \draw[qjoin]  ([yshift=1.5pt]d23.east) -- ([yshift=-4pt]e5.west);     
    \draw[qjoin]  ([yshift=-1.5pt]d23.east)-- (e24.west);                 
    \draw[qjoin]  ([yshift=-4.5pt]d23.east)-- (e33.west);                 
    \draw[qjoin]  ([yshift=-7.5pt]d23.east)-- ([yshift=4pt]e223.west);    
    \draw[qjoin]  ([yshift=2pt]d222.east)  -- ([yshift=-5pt]e24.west);    
    \draw[qjoin]  ([yshift=-2pt]d222.east) -- ([yshift=-4pt]e223.west);   
    \draw[qjoin]  ([yshift=-7pt]d222.east) -- (e2222.west);               

    \draw[qsplit] ([yshift=6pt]d2.east)   -- (e1.west);                    
    \draw[qsplit] ([yshift=7pt]d4.east)   -- (e3.west);                    
    \draw[qsplit] ([yshift=2pt]d4.east)   -- ([yshift=2.3pt]e22.west);     
    \draw[qsplit] ([yshift=7.5pt]d23.east)-- ([yshift=-5pt]e3.west);       
    \draw[qsplit] ([yshift=4.5pt]d23.east)-- ([yshift=-2.3pt]e22.west);    
    \draw[qsplit] ([yshift=7pt]d222.east) -- ([yshift=-7pt]e22.west);      

    \draw[qjoin] (2.8,-5.30) -- (3.7,-5.30);
    \node[anchor=west,font=\small] at (3.85,-5.30)
        {join: $(w_1,w_2)\to(w_1+w_2)$};
    \draw[qsplit] (10.2,-5.30) -- (11.1,-5.30);
    \node[anchor=west,font=\small] at (11.25,-5.30)
        {split: $(w_1+w_2)\to(w_1,w_2)$};
\end{tikzpicture}

%% file: paper.bbl
\begin{thebibliography}{47}%
\makeatletter
\providecommand \@ifxundefined [1]{%
 \@ifx{#1\undefined}
}%
\providecommand \@ifnum [1]{%
 \ifnum #1\expandafter \@firstoftwo
 \else \expandafter \@secondoftwo
 \fi
}%
\providecommand \@ifx [1]{%
 \ifx #1\expandafter \@firstoftwo
 \else \expandafter \@secondoftwo
 \fi
}%
\providecommand \natexlab [1]{#1}%
\providecommand \enquote  [1]{``#1''}%
\providecommand \bibnamefont  [1]{#1}%
\providecommand \bibfnamefont [1]{#1}%
\providecommand \citenamefont [1]{#1}%
\providecommand \href@noop [0]{\@secondoftwo}%
\providecommand \href [0]{\begingroup \@sanitize@url \@href}%
\providecommand \@href[1]{\@@startlink{#1}\@@href}%
\providecommand \@@href[1]{\endgroup#1\@@endlink}%
\providecommand \@sanitize@url [0]{\catcode `\\12\catcode `\$12\catcode
  `\&12\catcode `\#12\catcode `\^12\catcode `\_12\catcode `\%12\relax}%
\providecommand \@@startlink[1]{}%
\providecommand \@@endlink[0]{}%
\providecommand \url  [0]{\begingroup\@sanitize@url \@url }%
\providecommand \@url [1]{\endgroup\@href {#1}{\urlprefix }}%
\providecommand \urlprefix  [0]{URL }%
\providecommand \Eprint [0]{\href }%
\providecommand \doibase [0]{https://doi.org/}%
\providecommand \selectlanguage [0]{\@gobble}%
\providecommand \bibinfo  [0]{\@secondoftwo}%
\providecommand \bibfield  [0]{\@secondoftwo}%
\providecommand \translation [1]{[#1]}%
\providecommand \BibitemOpen [0]{}%
\providecommand \bibitemStop [0]{}%
\providecommand \bibitemNoStop [0]{.\EOS\space}%
\providecommand \EOS [0]{\spacefactor3000\relax}%
\providecommand \BibitemShut  [1]{\csname bibitem#1\endcsname}%
\let\auto@bib@innerbib\@empty
\bibitem [{\citenamefont {Bohigas}\ \emph {et~al.}(1984)\citenamefont
  {Bohigas}, \citenamefont {Giannoni},\ and\ \citenamefont
  {Schmit}}]{Bohigas:1984}%
  \BibitemOpen
  \bibfield  {author} {\bibinfo {author} {\bibfnamefont {O.}~\bibnamefont
  {Bohigas}}, \bibinfo {author} {\bibfnamefont {M.~J.}\ \bibnamefont
  {Giannoni}},\ and\ \bibinfo {author} {\bibfnamefont {C.}~\bibnamefont
  {Schmit}},\ }\bibfield  {title} {\bibinfo {title} {Characterization of
  chaotic quantum spectra and universality of level fluctuation laws},\ }\href
  {https://doi.org/10.1103/PhysRevLett.52.1} {\bibfield  {journal} {\bibinfo
  {journal} {Phys. Rev. Lett.}\ }\textbf {\bibinfo {volume} {52}},\ \bibinfo
  {pages} {1} (\bibinfo {year} {1984})}\BibitemShut {NoStop}%
\bibitem [{\citenamefont {Guhr}\ \emph {et~al.}(1998)\citenamefont {Guhr},
  \citenamefont {M{\"u}ller-Groeling},\ and\ \citenamefont
  {Weidenm{\"u}ller}}]{Guhr:1998}%
  \BibitemOpen
  \bibfield  {author} {\bibinfo {author} {\bibfnamefont {T.}~\bibnamefont
  {Guhr}}, \bibinfo {author} {\bibfnamefont {A.}~\bibnamefont
  {M{\"u}ller-Groeling}},\ and\ \bibinfo {author} {\bibfnamefont {H.~A.}\
  \bibnamefont {Weidenm{\"u}ller}},\ }\bibfield  {title} {\bibinfo {title}
  {Random-matrix theories in quantum physics: common concepts},\ }\href
  {https://doi.org/10.1016/S0370-1573(97)00088-4} {\bibfield  {journal}
  {\bibinfo  {journal} {Phys. Rept.}\ }\textbf {\bibinfo {volume} {299}},\
  \bibinfo {pages} {189} (\bibinfo {year} {1998})},\ \Eprint
  {https://arxiv.org/abs/cond-mat/9707301} {arXiv:cond-mat/9707301}
  \BibitemShut {NoStop}%
\bibitem [{\citenamefont {Haake}(2010)}]{Haake:2010}%
  \BibitemOpen
  \bibfield  {author} {\bibinfo {author} {\bibfnamefont {F.}~\bibnamefont
  {Haake}},\ }\href {https://doi.org/10.1007/978-3-642-05428-0} {\emph
  {\bibinfo {title} {Quantum Signatures of Chaos}}},\ \bibinfo {edition} {3rd}\
  ed.\ (\bibinfo  {publisher} {Springer},\ \bibinfo {address} {Berlin},\
  \bibinfo {year} {2010})\BibitemShut {NoStop}%
\bibitem [{\citenamefont {Berry}\ and\ \citenamefont
  {Tabor}(1977)}]{Berry:1977}%
  \BibitemOpen
  \bibfield  {author} {\bibinfo {author} {\bibfnamefont {M.~V.}\ \bibnamefont
  {Berry}}\ and\ \bibinfo {author} {\bibfnamefont {M.}~\bibnamefont {Tabor}},\
  }\bibfield  {title} {\bibinfo {title} {Level clustering in the regular
  spectrum},\ }\href {https://doi.org/10.1098/rspa.1977.0140} {\bibfield
  {journal} {\bibinfo  {journal} {Proc. R. Soc. Lond. A}\ }\textbf {\bibinfo
  {volume} {356}},\ \bibinfo {pages} {375} (\bibinfo {year}
  {1977})}\BibitemShut {NoStop}%
\bibitem [{\citenamefont {Shenker}\ and\ \citenamefont
  {Stanford}(2014)}]{Shenker:2013pqa}%
  \BibitemOpen
  \bibfield  {author} {\bibinfo {author} {\bibfnamefont {S.~H.}\ \bibnamefont
  {Shenker}}\ and\ \bibinfo {author} {\bibfnamefont {D.}~\bibnamefont
  {Stanford}},\ }\bibfield  {title} {\bibinfo {title} {{Black holes and the
  butterfly effect}},\ }\href {https://doi.org/10.1007/JHEP03(2014)067}
  {\bibfield  {journal} {\bibinfo  {journal} {JHEP}\ }\textbf {\bibinfo
  {volume} {03}}\bibfield  {number} {\bibinfo  {number} { (2014)},\ \bibinfo
  {pages} {067}},\ }\Eprint {https://arxiv.org/abs/1306.0622} {arXiv:1306.0622
  [hep-th]} \BibitemShut {NoStop}%
\bibitem [{\citenamefont {Maldacena}\ \emph {et~al.}(2016)\citenamefont
  {Maldacena}, \citenamefont {Shenker},\ and\ \citenamefont
  {Stanford}}]{Maldacena:2015waa}%
  \BibitemOpen
  \bibfield  {author} {\bibinfo {author} {\bibfnamefont {J.}~\bibnamefont
  {Maldacena}}, \bibinfo {author} {\bibfnamefont {S.~H.}\ \bibnamefont
  {Shenker}},\ and\ \bibinfo {author} {\bibfnamefont {D.}~\bibnamefont
  {Stanford}},\ }\bibfield  {title} {\bibinfo {title} {{A bound on chaos}},\
  }\href {https://doi.org/10.1007/JHEP08(2016)106} {\bibfield  {journal}
  {\bibinfo  {journal} {JHEP}\ }\textbf {\bibinfo {volume} {08}}\bibfield
  {number} {\bibinfo  {number} { (2016)},\ \bibinfo {pages} {106}},\ }\Eprint
  {https://arxiv.org/abs/1503.01409} {arXiv:1503.01409 [hep-th]} \BibitemShut
  {NoStop}%
\bibitem [{\citenamefont {Cotler}\ \emph {et~al.}(2017)\citenamefont {Cotler},
  \citenamefont {Gur-Ari}, \citenamefont {Hanada}, \citenamefont {Polchinski},
  \citenamefont {Saad}, \citenamefont {Shenker}, \citenamefont {Stanford},
  \citenamefont {Streicher},\ and\ \citenamefont {Tezuka}}]{Cotler:2016fpe}%
  \BibitemOpen
  \bibfield  {author} {\bibinfo {author} {\bibfnamefont {J.~S.}\ \bibnamefont
  {Cotler}}, \bibinfo {author} {\bibfnamefont {G.}~\bibnamefont {Gur-Ari}},
  \bibinfo {author} {\bibfnamefont {M.}~\bibnamefont {Hanada}}, \bibinfo
  {author} {\bibfnamefont {J.}~\bibnamefont {Polchinski}}, \bibinfo {author}
  {\bibfnamefont {P.}~\bibnamefont {Saad}}, \bibinfo {author} {\bibfnamefont
  {S.~H.}\ \bibnamefont {Shenker}}, \bibinfo {author} {\bibfnamefont
  {D.}~\bibnamefont {Stanford}}, \bibinfo {author} {\bibfnamefont
  {A.}~\bibnamefont {Streicher}},\ and\ \bibinfo {author} {\bibfnamefont
  {M.}~\bibnamefont {Tezuka}},\ }\bibfield  {title} {\bibinfo {title} {{Black
  Holes and Random Matrices}},\ }\href
  {https://doi.org/10.1007/JHEP05(2017)118} {\bibfield  {journal} {\bibinfo
  {journal} {JHEP}\ }\textbf {\bibinfo {volume} {05}}\bibfield  {number}
  {\bibinfo  {number} { (2017)},\ \bibinfo {pages} {118}},\ }\bibinfo {note}
  {[Erratum: JHEP 09, 002 (2018)]},\ \Eprint {https://arxiv.org/abs/1611.04650}
  {arXiv:1611.04650 [hep-th]} \BibitemShut {NoStop}%
\bibitem [{\citenamefont {You}\ \emph {et~al.}(2017)\citenamefont {You},
  \citenamefont {Ludwig},\ and\ \citenamefont {Xu}}]{You:2016ldz}%
  \BibitemOpen
  \bibfield  {author} {\bibinfo {author} {\bibfnamefont {Y.-Z.}\ \bibnamefont
  {You}}, \bibinfo {author} {\bibfnamefont {A.~W.~W.}\ \bibnamefont {Ludwig}},\
  and\ \bibinfo {author} {\bibfnamefont {C.}~\bibnamefont {Xu}},\ }\bibfield
  {title} {\bibinfo {title} {{Sachdev-Ye-Kitaev Model and Thermalization on the
  Boundary of Many-Body Localized Fermionic Symmetry Protected Topological
  States}},\ }\href {https://doi.org/10.1103/PhysRevB.95.115150} {\bibfield
  {journal} {\bibinfo  {journal} {Phys. Rev. B}\ }\textbf {\bibinfo {volume}
  {95}},\ \bibinfo {pages} {115150} (\bibinfo {year} {2017})},\ \Eprint
  {https://arxiv.org/abs/1602.06964} {arXiv:1602.06964 [cond-mat.str-el]}
  \BibitemShut {NoStop}%
\bibitem [{\citenamefont {McLoughlin}\ \emph {et~al.}(2023)\citenamefont
  {McLoughlin}, \citenamefont {Pereira},\ and\ \citenamefont
  {Spiering}}]{McLoughlin:2020zew}%
  \BibitemOpen
  \bibfield  {author} {\bibinfo {author} {\bibfnamefont {T.}~\bibnamefont
  {McLoughlin}}, \bibinfo {author} {\bibfnamefont {R.}~\bibnamefont
  {Pereira}},\ and\ \bibinfo {author} {\bibfnamefont {A.}~\bibnamefont
  {Spiering}},\ }\bibfield  {title} {\bibinfo {title} {{Quantum chaos in
  perturbative super-Yang-Mills Theory}},\ }\href
  {https://doi.org/10.21468/SciPostPhys.14.3.049} {\bibfield  {journal}
  {\bibinfo  {journal} {SciPost Phys.}\ }\textbf {\bibinfo {volume} {14}},\
  \bibinfo {pages} {049} (\bibinfo {year} {2023})},\ \Eprint
  {https://arxiv.org/abs/2011.04633} {arXiv:2011.04633 [hep-th]} \BibitemShut
  {NoStop}%
\bibitem [{\citenamefont {McLoughlin}\ and\ \citenamefont
  {Spiering}(2022)}]{McLoughlin:2022jyt}%
  \BibitemOpen
  \bibfield  {author} {\bibinfo {author} {\bibfnamefont {T.}~\bibnamefont
  {McLoughlin}}\ and\ \bibinfo {author} {\bibfnamefont {A.}~\bibnamefont
  {Spiering}},\ }\bibfield  {title} {\bibinfo {title} {{Chaotic spin chains in
  AdS/CFT}},\ }\href {https://doi.org/10.1007/JHEP09(2022)240} {\bibfield
  {journal} {\bibinfo  {journal} {JHEP}\ }\textbf {\bibinfo {volume}
  {09}}\bibfield  {number} {\bibinfo  {number} { (2022)},\ \bibinfo {pages}
  {240}},\ }\Eprint {https://arxiv.org/abs/2202.12075} {arXiv:2202.12075
  [hep-th]} \BibitemShut {NoStop}%
\bibitem [{\citenamefont {Chen}\ \emph {et~al.}(2025)\citenamefont {Chen},
  \citenamefont {Lin},\ and\ \citenamefont {Shenker}}]{Chen:2024oqv}%
  \BibitemOpen
  \bibfield  {author} {\bibinfo {author} {\bibfnamefont {Y.}~\bibnamefont
  {Chen}}, \bibinfo {author} {\bibfnamefont {H.~W.}\ \bibnamefont {Lin}},\ and\
  \bibinfo {author} {\bibfnamefont {S.~H.}\ \bibnamefont {Shenker}},\
  }\bibfield  {title} {\bibinfo {title} {{BPS chaos}},\ }\href
  {https://doi.org/10.21468/SciPostPhys.18.2.072} {\bibfield  {journal}
  {\bibinfo  {journal} {SciPost Phys.}\ }\textbf {\bibinfo {volume} {18}},\
  \bibinfo {pages} {072} (\bibinfo {year} {2025})},\ \Eprint
  {https://arxiv.org/abs/2407.19387} {arXiv:2407.19387 [hep-th]} \BibitemShut
  {NoStop}%
\bibitem [{\citenamefont {Gaberdiel}\ \emph
  {et~al.}(2026{\natexlab{a}})\citenamefont {Gaberdiel}, \citenamefont
  {Nairz},\ and\ \citenamefont {Peng}}]{Gaberdiel:2026jor}%
  \BibitemOpen
  \bibfield  {author} {\bibinfo {author} {\bibfnamefont {M.~R.}\ \bibnamefont
  {Gaberdiel}}, \bibinfo {author} {\bibfnamefont {B.}~\bibnamefont {Nairz}},\
  and\ \bibinfo {author} {\bibfnamefont {C.}~\bibnamefont {Peng}},\ }\href@noop
  {} {\bibinfo {title} {{Non-planar corrections in the symmetric orbifold}}}
  (\bibinfo {year} {2026}{\natexlab{a}}),\ \Eprint
  {https://arxiv.org/abs/2605.06465} {arXiv:2605.06465 [hep-th]} \BibitemShut
  {NoStop}%
\bibitem [{\citenamefont {Zhang}(2026)}]{Zhang:2026jnf}%
  \BibitemOpen
  \bibfield  {author} {\bibinfo {author} {\bibfnamefont {H.}~\bibnamefont
  {Zhang}},\ }\href@noop {} {\bibinfo {title} {{Signatures of Quantum Chaos in
  the D1D5 System}}} (\bibinfo {year} {2026}),\ \Eprint
  {https://arxiv.org/abs/2605.18725} {arXiv:2605.18725 [hep-th]} \BibitemShut
  {NoStop}%
\bibitem [{\citenamefont {Haehl}\ and\ \citenamefont
  {Rozali}(2026)}]{Haehl:2026fhx}%
  \BibitemOpen
  \bibfield  {author} {\bibinfo {author} {\bibfnamefont {F.~M.}\ \bibnamefont
  {Haehl}}\ and\ \bibinfo {author} {\bibfnamefont {M.}~\bibnamefont {Rozali}},\
  }\href@noop {} {\bibinfo {title} {{Onset of quantum chaos in a family of
  two-dimensional conformal field theories}}} (\bibinfo {year} {2026}),\
  \Eprint {https://arxiv.org/abs/2611.26694} {arXiv:2611.26694 [hep-th]}
  \BibitemShut {NoStop}%
\bibitem [{\citenamefont {Gaberdiel}\ \emph
  {et~al.}(2026{\natexlab{b}})\citenamefont {Gaberdiel}, \citenamefont
  {Nairz},\ and\ \citenamefont {Peng}}]{Gaberdiel:2026uaw}%
  \BibitemOpen
  \bibfield  {author} {\bibinfo {author} {\bibfnamefont {M.~R.}\ \bibnamefont
  {Gaberdiel}}, \bibinfo {author} {\bibfnamefont {B.}~\bibnamefont {Nairz}},\
  and\ \bibinfo {author} {\bibfnamefont {C.}~\bibnamefont {Peng}},\ }\href@noop
  {} {\bibinfo {title} {{From Integrability to Chaos in Tensionless AdS3 String
  Theory}}} (\bibinfo {year} {2026}{\natexlab{b}}),\ \Eprint
  {https://arxiv.org/abs/2611.25576} {arXiv:2611.25576 [hep-th]} \BibitemShut
  {NoStop}%
\bibitem [{\citenamefont {Gava}\ and\ \citenamefont
  {Narain}(2002)}]{Gava:2002xb}%
  \BibitemOpen
  \bibfield  {author} {\bibinfo {author} {\bibfnamefont {E.}~\bibnamefont
  {Gava}}\ and\ \bibinfo {author} {\bibfnamefont {K.~S.}\ \bibnamefont
  {Narain}},\ }\bibfield  {title} {\bibinfo {title} {{Proving the PP wave /
  CFT(2) duality}},\ }\href {https://doi.org/10.1088/1126-6708/2002/12/023}
  {\bibfield  {journal} {\bibinfo  {journal} {JHEP}\ }\textbf {\bibinfo
  {volume} {12}}\bibfield  {number} {\bibinfo  {number} { (2002)},\ \bibinfo
  {pages} {023}},\ }\Eprint {https://arxiv.org/abs/hep-th/0208081}
  {arXiv:hep-th/0208081} \BibitemShut {NoStop}%
\bibitem [{\citenamefont {Avery}\ \emph
  {et~al.}(2010{\natexlab{a}})\citenamefont {Avery}, \citenamefont
  {Chowdhury},\ and\ \citenamefont {Mathur}}]{Avery:2010er}%
  \BibitemOpen
  \bibfield  {author} {\bibinfo {author} {\bibfnamefont {S.~G.}\ \bibnamefont
  {Avery}}, \bibinfo {author} {\bibfnamefont {B.~D.}\ \bibnamefont
  {Chowdhury}},\ and\ \bibinfo {author} {\bibfnamefont {S.~D.}\ \bibnamefont
  {Mathur}},\ }\bibfield  {title} {\bibinfo {title} {{Deforming the D1D5 CFT
  away from the orbifold point}},\ }\href
  {https://doi.org/10.1007/JHEP06(2010)031} {\bibfield  {journal} {\bibinfo
  {journal} {JHEP}\ }\textbf {\bibinfo {volume} {06}}\bibfield  {number}
  {\bibinfo  {number} { (2010)},\ \bibinfo {pages} {031}},\ }\Eprint
  {https://arxiv.org/abs/1002.3132} {arXiv:1002.3132 [hep-th]} \BibitemShut
  {NoStop}%
\bibitem [{\citenamefont {Avery}\ \emph
  {et~al.}(2010{\natexlab{b}})\citenamefont {Avery}, \citenamefont
  {Chowdhury},\ and\ \citenamefont {Mathur}}]{Avery:2010hs}%
  \BibitemOpen
  \bibfield  {author} {\bibinfo {author} {\bibfnamefont {S.~G.}\ \bibnamefont
  {Avery}}, \bibinfo {author} {\bibfnamefont {B.~D.}\ \bibnamefont
  {Chowdhury}},\ and\ \bibinfo {author} {\bibfnamefont {S.~D.}\ \bibnamefont
  {Mathur}},\ }\bibfield  {title} {\bibinfo {title} {{Excitations in the
  deformed D1D5 CFT}},\ }\href {https://doi.org/10.1007/JHEP06(2010)032}
  {\bibfield  {journal} {\bibinfo  {journal} {JHEP}\ }\textbf {\bibinfo
  {volume} {06}}\bibfield  {number} {\bibinfo  {number} { (2010)},\ \bibinfo
  {pages} {032}},\ }\Eprint {https://arxiv.org/abs/1003.2746} {arXiv:1003.2746
  [hep-th]} \BibitemShut {NoStop}%
\bibitem [{\citenamefont {Gaberdiel}\ \emph {et~al.}(2015)\citenamefont
  {Gaberdiel}, \citenamefont {Peng},\ and\ \citenamefont
  {Zadeh}}]{Gaberdiel:2015uca}%
  \BibitemOpen
  \bibfield  {author} {\bibinfo {author} {\bibfnamefont {M.~R.}\ \bibnamefont
  {Gaberdiel}}, \bibinfo {author} {\bibfnamefont {C.}~\bibnamefont {Peng}},\
  and\ \bibinfo {author} {\bibfnamefont {I.~G.}\ \bibnamefont {Zadeh}},\
  }\bibfield  {title} {\bibinfo {title} {{Higgsing the stringy higher spin
  symmetry}},\ }\href {https://doi.org/10.1007/JHEP10(2015)101} {\bibfield
  {journal} {\bibinfo  {journal} {JHEP}\ }\textbf {\bibinfo {volume}
  {10}}\bibfield  {number} {\bibinfo  {number} { (2015)},\ \bibinfo {pages}
  {101}},\ }\Eprint {https://arxiv.org/abs/1506.02045} {arXiv:1506.02045
  [hep-th]} \BibitemShut {NoStop}%
\bibitem [{\citenamefont {Guo}\ and\ \citenamefont
  {Mathur}(2020{\natexlab{a}})}]{Guo:2019ady}%
  \BibitemOpen
  \bibfield  {author} {\bibinfo {author} {\bibfnamefont {B.}~\bibnamefont
  {Guo}}\ and\ \bibinfo {author} {\bibfnamefont {S.~D.}\ \bibnamefont
  {Mathur}},\ }\bibfield  {title} {\bibinfo {title} {{Lifting of level-1 states
  in the D1D5 CFT}},\ }\href {https://doi.org/10.1007/JHEP03(2020)028}
  {\bibfield  {journal} {\bibinfo  {journal} {JHEP}\ }\textbf {\bibinfo
  {volume} {03}}\bibfield  {number} {\bibinfo  {number} { (2020)},\ \bibinfo
  {pages} {028}},\ }\Eprint {https://arxiv.org/abs/1912.05567}
  {arXiv:1912.05567 [hep-th]} \BibitemShut {NoStop}%
\bibitem [{\citenamefont {Keller}\ and\ \citenamefont
  {Zadeh}(2020)}]{Keller:2019suk}%
  \BibitemOpen
  \bibfield  {author} {\bibinfo {author} {\bibfnamefont {C.~A.}\ \bibnamefont
  {Keller}}\ and\ \bibinfo {author} {\bibfnamefont {I.~G.}\ \bibnamefont
  {Zadeh}},\ }\bibfield  {title} {\bibinfo {title} {{Lifting $\frac{1}{4}$-BPS
  States on K$3$ and Mathieu Moonshine}},\ }\href
  {https://doi.org/10.1007/s00220-020-03721-4} {\bibfield  {journal} {\bibinfo
  {journal} {Commun. Math. Phys.}\ }\textbf {\bibinfo {volume} {377}},\
  \bibinfo {pages} {225} (\bibinfo {year} {2020})},\ \Eprint
  {https://arxiv.org/abs/1905.00035} {arXiv:1905.00035 [hep-th]} \BibitemShut
  {NoStop}%
\bibitem [{\citenamefont {Guo}\ and\ \citenamefont
  {Mathur}(2020{\natexlab{b}})}]{Guo:2020gxm}%
  \BibitemOpen
  \bibfield  {author} {\bibinfo {author} {\bibfnamefont {B.}~\bibnamefont
  {Guo}}\ and\ \bibinfo {author} {\bibfnamefont {S.~D.}\ \bibnamefont
  {Mathur}},\ }\bibfield  {title} {\bibinfo {title} {{Lifting at higher levels
  in the D1D5 CFT}},\ }\href {https://doi.org/10.1007/JHEP11(2020)145}
  {\bibfield  {journal} {\bibinfo  {journal} {JHEP}\ }\textbf {\bibinfo
  {volume} {11}}\bibfield  {number} {\bibinfo  {number} { (2020)},\ \bibinfo
  {pages} {145}},\ }\Eprint {https://arxiv.org/abs/2008.01274}
  {arXiv:2008.01274 [hep-th]} \BibitemShut {NoStop}%
\bibitem [{\citenamefont {Benjamin}\ \emph {et~al.}(2021)\citenamefont
  {Benjamin}, \citenamefont {Keller},\ and\ \citenamefont
  {Zadeh}}]{Benjamin:2021zkn}%
  \BibitemOpen
  \bibfield  {author} {\bibinfo {author} {\bibfnamefont {N.}~\bibnamefont
  {Benjamin}}, \bibinfo {author} {\bibfnamefont {C.~A.}\ \bibnamefont
  {Keller}},\ and\ \bibinfo {author} {\bibfnamefont {I.~G.}\ \bibnamefont
  {Zadeh}},\ }\bibfield  {title} {\bibinfo {title} {{Lifting 1/4-BPS states in
  AdS$_{3}${\texttimes} S$^{3}${\texttimes} T$^{4}$}},\ }\href
  {https://doi.org/10.1007/JHEP10(2021)089} {\bibfield  {journal} {\bibinfo
  {journal} {JHEP}\ }\textbf {\bibinfo {volume} {10}}\bibfield  {number}
  {\bibinfo  {number} { (2021)},\ \bibinfo {pages} {089}},\ }\Eprint
  {https://arxiv.org/abs/2107.00655} {arXiv:2107.00655 [hep-th]} \BibitemShut
  {NoStop}%
\bibitem [{\citenamefont {Gaberdiel}\ \emph {et~al.}(2024)\citenamefont
  {Gaberdiel}, \citenamefont {Gopakumar},\ and\ \citenamefont
  {Nairz}}]{Gaberdiel:2023lco}%
  \BibitemOpen
  \bibfield  {author} {\bibinfo {author} {\bibfnamefont {M.~R.}\ \bibnamefont
  {Gaberdiel}}, \bibinfo {author} {\bibfnamefont {R.}~\bibnamefont
  {Gopakumar}},\ and\ \bibinfo {author} {\bibfnamefont {B.}~\bibnamefont
  {Nairz}},\ }\bibfield  {title} {\bibinfo {title} {{Beyond the tensionless
  limit: integrability in the symmetric orbifold}},\ }\href
  {https://doi.org/10.1007/JHEP06(2024)030} {\bibfield  {journal} {\bibinfo
  {journal} {JHEP}\ }\textbf {\bibinfo {volume} {06}}\bibfield  {number}
  {\bibinfo  {number} { (2024)},\ \bibinfo {pages} {030}},\ }\Eprint
  {https://arxiv.org/abs/2312.13288} {arXiv:2312.13288 [hep-th]} \BibitemShut
  {NoStop}%
\bibitem [{\citenamefont {Frolov}\ and\ \citenamefont
  {Sfondrini}(2024)}]{Frolov:2023pjw}%
  \BibitemOpen
  \bibfield  {author} {\bibinfo {author} {\bibfnamefont {S.}~\bibnamefont
  {Frolov}}\ and\ \bibinfo {author} {\bibfnamefont {A.}~\bibnamefont
  {Sfondrini}},\ }\bibfield  {title} {\bibinfo {title} {{Comments on
  integrability in the symmetric orbifold}},\ }\href
  {https://doi.org/10.1007/JHEP08(2024)179} {\bibfield  {journal} {\bibinfo
  {journal} {JHEP}\ }\textbf {\bibinfo {volume} {08}}\bibfield  {number}
  {\bibinfo  {number} { (2024)},\ \bibinfo {pages} {179}},\ }\Eprint
  {https://arxiv.org/abs/2312.14114} {arXiv:2312.14114 [hep-th]} \BibitemShut
  {NoStop}%
\bibitem [{\citenamefont {Gaberdiel}\ \emph {et~al.}(2025)\citenamefont
  {Gaberdiel}, \citenamefont {Lichtner},\ and\ \citenamefont
  {Nairz}}]{Gaberdiel:2024nge}%
  \BibitemOpen
  \bibfield  {author} {\bibinfo {author} {\bibfnamefont {M.~R.}\ \bibnamefont
  {Gaberdiel}}, \bibinfo {author} {\bibfnamefont {F.}~\bibnamefont
  {Lichtner}},\ and\ \bibinfo {author} {\bibfnamefont {B.}~\bibnamefont
  {Nairz}},\ }\bibfield  {title} {\bibinfo {title} {{Anomalous dimensions in
  the symmetric orbifold}},\ }\href {https://doi.org/10.1007/JHEP05(2025)084}
  {\bibfield  {journal} {\bibinfo  {journal} {JHEP}\ }\textbf {\bibinfo
  {volume} {05}}\bibfield  {number} {\bibinfo  {number} { (2025)},\ \bibinfo
  {pages} {084}},\ }\Eprint {https://arxiv.org/abs/2411.17612}
  {arXiv:2411.17612 [hep-th]} \BibitemShut {NoStop}%
\bibitem [{\citenamefont {Gaberdiel}\ and\ \citenamefont
  {Meur}(2026)}]{Gaberdiel:2025smz}%
  \BibitemOpen
  \bibfield  {author} {\bibinfo {author} {\bibfnamefont {M.~R.}\ \bibnamefont
  {Gaberdiel}}\ and\ \bibinfo {author} {\bibfnamefont {I.~L.}\ \bibnamefont
  {Meur}},\ }\bibfield  {title} {\bibinfo {title} {{The triplet perturbation of
  the symmetric orbifold}},\ }\href {https://doi.org/10.1007/JHEP03(2026)231}
  {\bibfield  {journal} {\bibinfo  {journal} {JHEP}\ }\textbf {\bibinfo
  {volume} {03}}\bibfield  {number} {\bibinfo  {number} { (2026)},\ \bibinfo
  {pages} {231}},\ }\Eprint {https://arxiv.org/abs/2509.03132}
  {arXiv:2509.03132 [hep-th]} \BibitemShut {NoStop}%
\bibitem [{\citenamefont {Bintanja}\ \emph {et~al.}(2026)\citenamefont
  {Bintanja}, \citenamefont {Gaikwad},\ and\ \citenamefont
  {Rathore}}]{Bintanja:2026uwk}%
  \BibitemOpen
  \bibfield  {author} {\bibinfo {author} {\bibfnamefont {S.}~\bibnamefont
  {Bintanja}}, \bibinfo {author} {\bibfnamefont {A.~P.}\ \bibnamefont
  {Gaikwad}},\ and\ \bibinfo {author} {\bibfnamefont {D.}~\bibnamefont
  {Rathore}},\ }\bibfield  {title} {\bibinfo {title} {{The Fate of 1/4-BPS
  States in the D1-D5 CFT}},\ }\href@noop {} {\  (\bibinfo {year} {2026})},\
  \Eprint {https://arxiv.org/abs/2610.36057} {arXiv:2610.36057 [hep-th]}
  \BibitemShut {NoStop}%
\bibitem [{Note1()}]{Note1}%
  \BibitemOpen
  \bibinfo {note} {See also other probes of chaos in the D1D5 system \cite
  {Balasubramanian:2016ids,Belin:2017jli,Lin:2022rzw,Lin:2022zxd,Chen:2024oqv,Belin:2025nqd,Chen:2026vml}}\BibitemShut
  {NoStop}%
\bibitem [{\citenamefont {Dijkgraaf}\ \emph {et~al.}(1997)\citenamefont
  {Dijkgraaf}, \citenamefont {Moore}, \citenamefont {Verlinde},\ and\
  \citenamefont {Verlinde}}]{Dijkgraaf:1996xw}%
  \BibitemOpen
  \bibfield  {author} {\bibinfo {author} {\bibfnamefont {R.}~\bibnamefont
  {Dijkgraaf}}, \bibinfo {author} {\bibfnamefont {G.~W.}\ \bibnamefont
  {Moore}}, \bibinfo {author} {\bibfnamefont {E.~P.}\ \bibnamefont
  {Verlinde}},\ and\ \bibinfo {author} {\bibfnamefont {H.~L.}\ \bibnamefont
  {Verlinde}},\ }\bibfield  {title} {\bibinfo {title} {{Elliptic genera of
  symmetric products and second quantized strings}},\ }\href
  {https://doi.org/10.1007/s002200050087} {\bibfield  {journal} {\bibinfo
  {journal} {Commun. Math. Phys.}\ }\textbf {\bibinfo {volume} {185}},\
  \bibinfo {pages} {197} (\bibinfo {year} {1997})},\ \Eprint
  {https://arxiv.org/abs/hep-th/9608096} {arXiv:hep-th/9608096} \BibitemShut
  {NoStop}%
\bibitem [{\citenamefont {Eguchi}\ and\ \citenamefont
  {Taormina}(1987)}]{Eguchi:1987sm}%
  \BibitemOpen
  \bibfield  {author} {\bibinfo {author} {\bibfnamefont {T.}~\bibnamefont
  {Eguchi}}\ and\ \bibinfo {author} {\bibfnamefont {A.}~\bibnamefont
  {Taormina}},\ }\bibfield  {title} {\bibinfo {title} {{Unitary Representations
  of $N=4$ Superconformal Algebra}},\ }\href
  {https://doi.org/10.1016/0370-2693(87)91679-0} {\bibfield  {journal}
  {\bibinfo  {journal} {Phys. Lett. B}\ }\textbf {\bibinfo {volume} {196}},\
  \bibinfo {pages} {75} (\bibinfo {year} {1987})}\BibitemShut {NoStop}%
\bibitem [{\citenamefont {Eguchi}\ and\ \citenamefont
  {Taormina}(1988)}]{Eguchi:1987wf}%
  \BibitemOpen
  \bibfield  {author} {\bibinfo {author} {\bibfnamefont {T.}~\bibnamefont
  {Eguchi}}\ and\ \bibinfo {author} {\bibfnamefont {A.}~\bibnamefont
  {Taormina}},\ }\bibfield  {title} {\bibinfo {title} {{Character Formulas for
  the $N=4$ Superconformal Algebra}},\ }\href
  {https://doi.org/10.1016/0370-2693(88)90778-2} {\bibfield  {journal}
  {\bibinfo  {journal} {Phys. Lett. B}\ }\textbf {\bibinfo {volume} {200}},\
  \bibinfo {pages} {315} (\bibinfo {year} {1988})}\BibitemShut {NoStop}%
\bibitem [{\citenamefont {Guo}\ and\ \citenamefont
  {Mathur}(2019)}]{Guo:2019pzk}%
  \BibitemOpen
  \bibfield  {author} {\bibinfo {author} {\bibfnamefont {B.}~\bibnamefont
  {Guo}}\ and\ \bibinfo {author} {\bibfnamefont {S.~D.}\ \bibnamefont
  {Mathur}},\ }\bibfield  {title} {\bibinfo {title} {{Lifting of states in
  2-dimensional $N = 4$ supersymmetric CFTs}},\ }\href
  {https://doi.org/10.1007/JHEP10(2019)155} {\bibfield  {journal} {\bibinfo
  {journal} {JHEP}\ }\textbf {\bibinfo {volume} {10}}\bibfield  {number}
  {\bibinfo  {number} { (2019)},\ \bibinfo {pages} {155}},\ }\Eprint
  {https://arxiv.org/abs/1905.11923} {arXiv:1905.11923 [hep-th]} \BibitemShut
  {NoStop}%
\bibitem [{\citenamefont {Chang}\ \emph {et~al.}(2026)\citenamefont {Chang},
  \citenamefont {Lin},\ and\ \citenamefont {Zhang}}]{Chang:2025rqy}%
  \BibitemOpen
  \bibfield  {author} {\bibinfo {author} {\bibfnamefont {C.-M.}\ \bibnamefont
  {Chang}}, \bibinfo {author} {\bibfnamefont {Y.-H.}\ \bibnamefont {Lin}},\
  and\ \bibinfo {author} {\bibfnamefont {H.}~\bibnamefont {Zhang}},\ }\bibfield
   {title} {\bibinfo {title} {{Fortuity in the D1-D5 system}},\ }\href
  {https://doi.org/10.21468/SciPostPhys.21.4.096} {\bibfield  {journal}
  {\bibinfo  {journal} {SciPost Phys.}\ }\textbf {\bibinfo {volume} {21}},\
  \bibinfo {pages} {096} (\bibinfo {year} {2026})},\ \Eprint
  {https://arxiv.org/abs/2501.05448} {arXiv:2501.05448 [hep-th]} \BibitemShut
  {NoStop}%
\bibitem [{\citenamefont {Chang}\ and\ \citenamefont
  {Zhang}(2025)}]{Chang:2025wgo}%
  \BibitemOpen
  \bibfield  {author} {\bibinfo {author} {\bibfnamefont {C.-M.}\ \bibnamefont
  {Chang}}\ and\ \bibinfo {author} {\bibfnamefont {H.}~\bibnamefont {Zhang}},\
  }\bibfield  {title} {\bibinfo {title} {{Fortuity and R-charge concentration
  in the D1-D5 CFT}},\ }\href@noop {} {\  (\bibinfo {year} {2025})},\ \Eprint
  {https://arxiv.org/abs/2511.23294} {arXiv:2511.23294 [hep-th]} \BibitemShut
  {NoStop}%
\bibitem [{\citenamefont {Benjamin}(2017)}]{Benjamin:2016pil}%
  \BibitemOpen
  \bibfield  {author} {\bibinfo {author} {\bibfnamefont {N.}~\bibnamefont
  {Benjamin}},\ }\bibfield  {title} {\bibinfo {title} {{A Refined Count of BPS
  States in the D1/D5 System}},\ }\href
  {https://doi.org/10.1007/JHEP06(2017)028} {\bibfield  {journal} {\bibinfo
  {journal} {JHEP}\ }\textbf {\bibinfo {volume} {06}}\bibfield  {number}
  {\bibinfo  {number} { (2017)},\ \bibinfo {pages} {028}},\ }\Eprint
  {https://arxiv.org/abs/1610.07607} {arXiv:1610.07607 [hep-th]} \BibitemShut
  {NoStop}%
\bibitem [{\citenamefont {Lunin}\ and\ \citenamefont
  {Mathur}(2002)}]{Lunin:2001pw}%
  \BibitemOpen
  \bibfield  {author} {\bibinfo {author} {\bibfnamefont {O.}~\bibnamefont
  {Lunin}}\ and\ \bibinfo {author} {\bibfnamefont {S.~D.}\ \bibnamefont
  {Mathur}},\ }\bibfield  {title} {\bibinfo {title} {{Three point functions for
  M(N) / S(N) orbifolds with N=4 supersymmetry}},\ }\href
  {https://doi.org/10.1007/s002200200638} {\bibfield  {journal} {\bibinfo
  {journal} {Commun. Math. Phys.}\ }\textbf {\bibinfo {volume} {227}},\
  \bibinfo {pages} {385} (\bibinfo {year} {2002})},\ \Eprint
  {https://arxiv.org/abs/hep-th/0103169} {arXiv:hep-th/0103169} \BibitemShut
  {NoStop}%
\bibitem [{Note2()}]{Note2}%
  \BibitemOpen
  \bibinfo {note} {This stabilization can also be checked from the fixed-charge
  coefficients of the refined orbifold BPS partition function, obtained from a
  DMVV-type product formula~\cite {Dijkgraaf:1996xw}.}\BibitemShut {Stop}%
\bibitem [{\citenamefont {Atas}\ \emph {et~al.}(2013)\citenamefont {Atas},
  \citenamefont {Bogomolny}, \citenamefont {Giraud},\ and\ \citenamefont
  {Roux}}]{Atas:2013ratios}%
  \BibitemOpen
  \bibfield  {author} {\bibinfo {author} {\bibfnamefont {Y.~Y.}\ \bibnamefont
  {Atas}}, \bibinfo {author} {\bibfnamefont {E.}~\bibnamefont {Bogomolny}},
  \bibinfo {author} {\bibfnamefont {O.}~\bibnamefont {Giraud}},\ and\ \bibinfo
  {author} {\bibfnamefont {G.}~\bibnamefont {Roux}},\ }\bibfield  {title}
  {\bibinfo {title} {The distribution of the ratio of consecutive level
  spacings in random matrix ensembles},\ }\href
  {https://doi.org/10.1103/PhysRevLett.110.084101} {\bibfield  {journal}
  {\bibinfo  {journal} {Phys. Rev. Lett.}\ }\textbf {\bibinfo {volume} {110}},\
  \bibinfo {pages} {084101} (\bibinfo {year} {2013})},\ \Eprint
  {https://arxiv.org/abs/1212.5611} {arXiv:1212.5611 [math-ph]} \BibitemShut
  {NoStop}%
\bibitem [{\citenamefont {Strominger}(1998)}]{Strominger:1997eq}%
  \BibitemOpen
  \bibfield  {author} {\bibinfo {author} {\bibfnamefont {A.}~\bibnamefont
  {Strominger}},\ }\bibfield  {title} {\bibinfo {title} {{Black hole entropy
  from near horizon microstates}},\ }\href
  {https://doi.org/10.1088/1126-6708/1998/02/009} {\bibfield  {journal}
  {\bibinfo  {journal} {JHEP}\ }\textbf {\bibinfo {volume} {02}}\bibfield
  {number} {\bibinfo  {number} { (1998)},\ \bibinfo {pages} {009}},\ }\Eprint
  {https://arxiv.org/abs/hep-th/9712251} {arXiv:hep-th/9712251} \BibitemShut
  {NoStop}%
\bibitem [{Note3()}]{Note3}%
  \BibitemOpen
  \bibinfo {note} {We use $h \sim N/4$ as a heuristic scale, since a black hole
  interpretation at a fixed charge sector also depends on the right-moving
  quantum numbers.}\BibitemShut {Stop}%
\bibitem [{\citenamefont {Balasubramanian}\ \emph {et~al.}(2017)\citenamefont
  {Balasubramanian}, \citenamefont {Craps}, \citenamefont {Czech},\ and\
  \citenamefont {S{\'a}rosi}}]{Balasubramanian:2016ids}%
  \BibitemOpen
  \bibfield  {author} {\bibinfo {author} {\bibfnamefont {V.}~\bibnamefont
  {Balasubramanian}}, \bibinfo {author} {\bibfnamefont {B.}~\bibnamefont
  {Craps}}, \bibinfo {author} {\bibfnamefont {B.}~\bibnamefont {Czech}},\ and\
  \bibinfo {author} {\bibfnamefont {G.}~\bibnamefont {S{\'a}rosi}},\ }\bibfield
   {title} {\bibinfo {title} {{Echoes of chaos from string theory black
  holes}},\ }\href {https://doi.org/10.1007/JHEP03(2017)154} {\bibfield
  {journal} {\bibinfo  {journal} {JHEP}\ }\textbf {\bibinfo {volume}
  {03}}\bibfield  {number} {\bibinfo  {number} { (2017)},\ \bibinfo {pages}
  {154}},\ }\Eprint {https://arxiv.org/abs/1612.04334} {arXiv:1612.04334
  [hep-th]} \BibitemShut {NoStop}%
\bibitem [{\citenamefont {Belin}(2017)}]{Belin:2017jli}%
  \BibitemOpen
  \bibfield  {author} {\bibinfo {author} {\bibfnamefont {A.}~\bibnamefont
  {Belin}},\ }\bibfield  {title} {\bibinfo {title} {{Permutation Orbifolds and
  Chaos}},\ }\href {https://doi.org/10.1007/JHEP11(2017)131} {\bibfield
  {journal} {\bibinfo  {journal} {JHEP}\ }\textbf {\bibinfo {volume}
  {11}}\bibfield  {number} {\bibinfo  {number} { (2017)},\ \bibinfo {pages}
  {131}},\ }\Eprint {https://arxiv.org/abs/1705.08451} {arXiv:1705.08451
  [hep-th]} \BibitemShut {NoStop}%
\bibitem [{\citenamefont {Lin}\ \emph {et~al.}(2023{\natexlab{a}})\citenamefont
  {Lin}, \citenamefont {Maldacena}, \citenamefont {Rozenberg},\ and\
  \citenamefont {Shan}}]{Lin:2022rzw}%
  \BibitemOpen
  \bibfield  {author} {\bibinfo {author} {\bibfnamefont {H.~W.}\ \bibnamefont
  {Lin}}, \bibinfo {author} {\bibfnamefont {J.}~\bibnamefont {Maldacena}},
  \bibinfo {author} {\bibfnamefont {L.}~\bibnamefont {Rozenberg}},\ and\
  \bibinfo {author} {\bibfnamefont {J.}~\bibnamefont {Shan}},\ }\bibfield
  {title} {\bibinfo {title} {{Holography for people with no time}},\ }\href
  {https://doi.org/10.21468/SciPostPhys.14.6.150} {\bibfield  {journal}
  {\bibinfo  {journal} {SciPost Phys.}\ }\textbf {\bibinfo {volume} {14}},\
  \bibinfo {pages} {150} (\bibinfo {year} {2023}{\natexlab{a}})},\ \Eprint
  {https://arxiv.org/abs/2207.00407} {arXiv:2207.00407 [hep-th]} \BibitemShut
  {NoStop}%
\bibitem [{\citenamefont {Lin}\ \emph {et~al.}(2023{\natexlab{b}})\citenamefont
  {Lin}, \citenamefont {Maldacena}, \citenamefont {Rozenberg},\ and\
  \citenamefont {Shan}}]{Lin:2022zxd}%
  \BibitemOpen
  \bibfield  {author} {\bibinfo {author} {\bibfnamefont {H.~W.}\ \bibnamefont
  {Lin}}, \bibinfo {author} {\bibfnamefont {J.}~\bibnamefont {Maldacena}},
  \bibinfo {author} {\bibfnamefont {L.}~\bibnamefont {Rozenberg}},\ and\
  \bibinfo {author} {\bibfnamefont {J.}~\bibnamefont {Shan}},\ }\bibfield
  {title} {\bibinfo {title} {{Looking at supersymmetric black holes for a very
  long time}},\ }\href {https://doi.org/10.21468/SciPostPhys.14.5.128}
  {\bibfield  {journal} {\bibinfo  {journal} {SciPost Phys.}\ }\textbf
  {\bibinfo {volume} {14}},\ \bibinfo {pages} {128} (\bibinfo {year}
  {2023}{\natexlab{b}})},\ \Eprint {https://arxiv.org/abs/2207.00408}
  {arXiv:2207.00408 [hep-th]} \BibitemShut {NoStop}%
\bibitem [{\citenamefont {Belin}\ \emph {et~al.}(2025)\citenamefont {Belin},
  \citenamefont {Bintanja}, \citenamefont {Castro},\ and\ \citenamefont
  {Knop}}]{Belin:2025nqd}%
  \BibitemOpen
  \bibfield  {author} {\bibinfo {author} {\bibfnamefont {A.}~\bibnamefont
  {Belin}}, \bibinfo {author} {\bibfnamefont {S.}~\bibnamefont {Bintanja}},
  \bibinfo {author} {\bibfnamefont {A.}~\bibnamefont {Castro}},\ and\ \bibinfo
  {author} {\bibfnamefont {W.}~\bibnamefont {Knop}},\ }\bibfield  {title}
  {\bibinfo {title} {{Symmetric product orbifold universality and the mirage of
  an emergent spacetime}},\ }\href {https://doi.org/10.1007/JHEP05(2025)190}
  {\bibfield  {journal} {\bibinfo  {journal} {JHEP}\ }\textbf {\bibinfo
  {volume} {05}}\bibfield  {number} {\bibinfo  {number} { (2025)},\ \bibinfo
  {pages} {190}},\ }\Eprint {https://arxiv.org/abs/2502.01734}
  {arXiv:2502.01734 [hep-th]} \BibitemShut {NoStop}%
\bibitem [{\citenamefont {Chen}\ \emph {et~al.}(2026)\citenamefont {Chen},
  \citenamefont {Colin-Ellerin}, \citenamefont {Mamroud},\ and\ \citenamefont
  {Papadodimas}}]{Chen:2026vml}%
  \BibitemOpen
  \bibfield  {author} {\bibinfo {author} {\bibfnamefont {Y.}~\bibnamefont
  {Chen}}, \bibinfo {author} {\bibfnamefont {S.}~\bibnamefont {Colin-Ellerin}},
  \bibinfo {author} {\bibfnamefont {O.}~\bibnamefont {Mamroud}},\ and\ \bibinfo
  {author} {\bibfnamefont {K.}~\bibnamefont {Papadodimas}},\ }\href@noop {}
  {\bibinfo {title} {{Chaos of Berry curvature for BPS microstates}}} (\bibinfo
  {year} {2026}),\ \Eprint {https://arxiv.org/abs/2604.23287} {arXiv:2604.23287
  [hep-th]} \BibitemShut {NoStop}%
\end{thebibliography}%
